\documentclass[12pt]{article}
\usepackage{epsf}
\usepackage[utf8]{inputenc}
\usepackage[english]{babel}
\usepackage{graphicx}

\begin{document}

\title{
{\bf The Odderon dominance in double diffractive dissociation of nucleons at ultrahigh energies}}
\author{A.A. Godizov\\
{\small {\it A.A. Logunov Institute for High Energy Physics}},\\ {\small {\it NRC ``Kurchatov Institute'', 142281 Protvino, Russia}}}
\date{}
\maketitle

\vskip-1.0cm

\begin{abstract}
Available data on the double diffractive dissociation (DDD) of nucleons at ultrahigh energies are analyzed in the framework of the Regge-eikonal approach with nonlinear Regge 
trajectories. It is demonstrated that, in contrast to the elastic diffractive scattering (EDS) and single diffractive dissociation (SDD) of nucleons in high-energy proton-proton and 
proton-antiproton collisions, in DDD the Odderon exchanges play a crucial role in the region of comparatively low missing masses. The Odderon dominance in this kinematic range of DDD 
could enable the extraction of the main parameters of the Odderon Regge trajectory (such as its intercept and slope) from the DDD data on the transverse momentum distribution that could 
be collected at the LHC.
\end{abstract}

\section*{1. Introduction}
The fraction of those events which are related to the so-called diffractive interaction of hadrons at high-energy colliders is significant. First of all, it concerns such processes as 
the EDS\linebreak ($\,p\,(\bar p)\,+\,p\to p\,(\bar p)\,+\,p\,$), SDD (\,$p\,(\bar p)\,+\,p\to p\,(\bar p)\,+\,X$), and DDD (\,$p\,(\bar p)\,+\,p\to X\,+\,Y$) of nucleons. These 
reactions together account for more than 40\% of the total number of events at the LHC and, at least, 20\% of events at other hadron colliders. The value of the transverse momentum 
transferred between the colliding particles in the diffractive regime is comparatively small (from 50 MeV to 2 GeV). Also, the observed EDS and SDD angular distributions point to the 
fact that the interaction of hadrons in this regime takes place at distances of 0.1\linebreak to 4 fm. As a consequence, perturbative QCD techniques turn out to be useless for treating 
the above-mentioned processes. Lattice QCD methods do not help either. Therefore, physicists have to exploit various phenomenological models for estimation of diffractive 
scattering observables. Models able to give a combined description of, at least, two different reactions of hadron diffraction are of particular value.

The most natural approach to theoretical interpretation of hadron diffractive interaction in high-energy collisions is provided by Regge theory \cite{collins}, wherein the amplitudes 
of hadron diffraction processes are described in terms of Reggeon exchanges between interacting hadrons and, as well, of Reggeon self-interaction. The main dynamical 
characteristics of Reggeons are their Regge trajectories (the relations between the corresponding Reggeon spin and its mass squared) and their couplings to hadrons. The analytic 
behavior of these functions is {\it a priori} unknown, {\it i.e.}, they should be calculated from QCD. However, even though unknown, they must be universal, namely, the same 
in different hadron-hadron reactions. The leading Reggeons are the supercritical $C$-even Pomeron, responsible for the growth of the hadron-hadron cross sections with energy, and the 
secondary (subcritical) Reggeons related to the mesons of the\linebreak $f$- and $\omega$-families and having a significant impact on the observables at the ISR and lower energies. 
The best-known Regge models that aim to describe both the nucleon-nucleon EDS and SDD observables at high and ultrahigh energies were proposed by the DL \cite{donnachie} and the KMR 
\cite{khoze}\linebreak groups. The characteristic feature of these models is the use of linear approximations to the Regge trajectories of both the Pomeron and secondary Reggeons. 
An alternative approach with essentially nonlinear approximations to Regge trajectories in the range of negative Mandelstam $t$ can be found in \cite{godizov,godizov1}. 

All the above-mentioned models ignore the influence of the Odderon (the Pomeron $C$-odd counterpart). Contrary to the Pomeron, the Odderon contributions to the Born amplitudes 
of the $p\,p$ and $p\,\bar p$ EDS are of opposite sign and, hence, the Odderon is responsible for the splitting between the $p\,p$ and $p\,\bar p$ EDS angular distributions at 
high energies. In 2021, the D0 and TOTEM Collaborations declared the observation of the Odderon impact on the nucleon-nucleon differential cross sections at ultrahigh energies 
in the vicinity of the diffraction dip \cite{d0totem}. However, the splitting effect is very tiny outside the dip region \cite{donnachie1}. The most likely reason for such 
subdominance is the weakness of the Odderon coupling to nucleons.

The aim of this paper is to demonstrate that, contrary to EDS and SDD, the Odderon impact on the DDD observables at the LHC energies is crucial and, thus, the DDD of nucleons at 
ultrahigh energies is much more suitable than the nucleon-nucleon EDS for studying the Odderon properties (first of all, its Regge trajectory) in experiments. 

\section*{2. Two-Reggeon model with nonlinear Regge trajectories for the DDD of nucleons at ultrahigh energies}

\begin{figure}[ht]
\vskip-0.5cm
\begin{center}
\includegraphics[height=6cm]{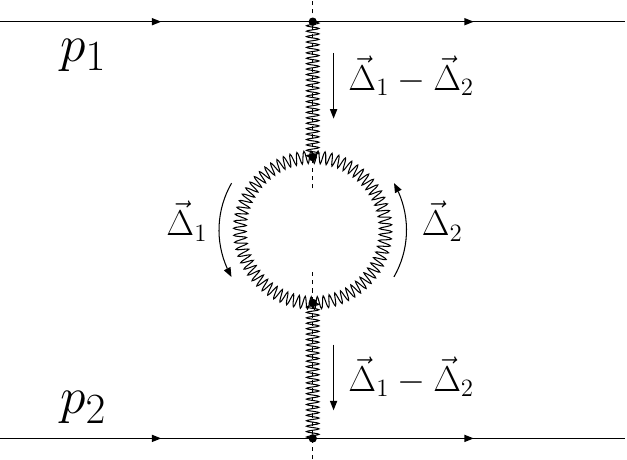}
\end{center}
\vskip-0.5cm
\caption{The diagram (with a vertical cut) for the PPP-interaction bare amplitude.}
\label{pomer}
\end{figure}
\vskip 0.3cm

Usually, the high-energy DDD of nucleons is considered in terms of the Mandelstam variables, $s=(p_1+p_2)^2$ and $t\approx-\vec\Delta_\perp^2$, and the missing masses, $M_X$ 
and $M_Y$, of two produced hadron systems separated each from the other by a significant (pseudo)rapidity gap. Here $p_1$ and $p_2$ are the 4-momenta of the incoming particles, and 
$\vec\Delta_\perp$ is the transverse momentum transferred. Below we omit the subscript ``$\perp$'' and treat all the nonscalar variables as vectors orthogonal to the beam axis.

The vast majority of Regge models for both the SDD and DDD at $\sqrt{s}>$ 500 GeV exploit the approximation of triple-Pomeron interaction 
which is grounded on the generalized optical theorem \cite{mueller} and valid in the kinematic regime 
$\sqrt{s}\gg \{M_X,M_Y\}\gg \{m_p,|\vec\Delta|\}$, where $m_p$ is the proton mass. The DDD bare amplitude in such an approximation (see Fig. \ref{pomer}) has the 
following form \cite{collins,ryutin}: 
\vskip -0.8cm
$$
T_{bare}(s\,,\, M_X\,,\,M_Y\,,\,\vec\Delta_1\,,\,\vec\Delta_2) = \left(i+\tan\frac{\pi(\alpha_{\rm P}(-\vec\Delta_1^2)-1)}{2}\right)
\left(-i+\tan\frac{\pi(\alpha_{\rm P}(-\vec\Delta_2^2)-1)}{2}\right)\times
$$
$$
\times\;\left[g^{(p)}_{\rm P}(-|\vec\Delta_1-\vec\Delta_2|^2)\right]^2\;
\left[g_{\rm PPP}(-\vec\Delta_1^2\,,\,-\vec\Delta_2^2\,,\,-|\vec\Delta_1-\vec\Delta_2|^2)\right]^2\;\times
$$
\vskip 0.1cm
\begin{equation}
\label{bare}
\times\;\;\pi^4\alpha'_{\rm P}(-\vec\Delta_1^2)\,\alpha'_{\rm P}(-\vec\Delta_2^2)\,\left[\alpha'_{\rm P}(-|\vec\Delta_1-\vec\Delta_2|^2)\right]^2\;\times
\end{equation}
\vskip 0.1cm
$$
\times\;\left(\frac{s}{2s_0}\right)^{\alpha_{\rm P}(-\vec\Delta_1^2)\,+\,\alpha_{\rm P}(-\vec\Delta_2^2)}
\left(\frac{M_X^{\,2}M_Y^{\,2}}{4s_0^2}\right)^{\alpha_{\rm P}(-|\vec\Delta_1-\vec\Delta_2|^2)\,-
\,\alpha_{\rm P}(-\vec\Delta_1^2)\,-\,\alpha_{\rm P}(-\vec\Delta_2^2)}\,,
$$
\vskip 0.2cm
\noindent where $s_0=1$ GeV$^2$, $\alpha_{\rm P}(t)$ is the Pomeron Regge trajectory, $g^{(p)}_{\rm P}(t)$ is the Pomeron coupling to nucleon, and the symmetric function 
$g_{\rm PPP}(t_1,t_2,t_3)$ is related to the PPP-interaction vertex. Such factors as $\pi\alpha'_{\rm P}$ and $2^{-\alpha_{\rm P}}$ are singled out within the Regge residue for the 
same reasons as in the case of EDS \cite{godizov}.

\begin{figure}[ht]
\vskip 0.4cm
\begin{center}
\includegraphics[height=11cm]{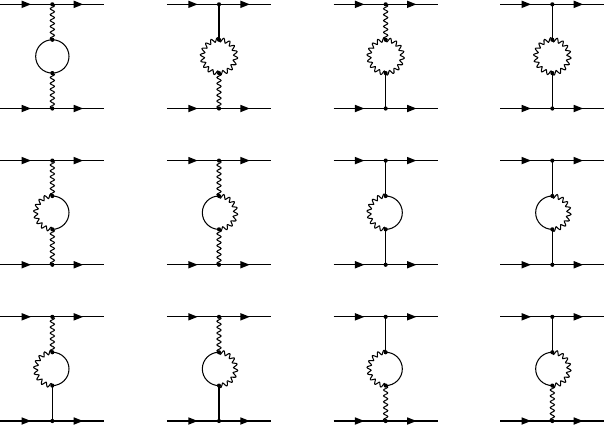}
\end{center}
\vskip 0.0cm
\caption{Additional terms for the DDD amplified bare amplitude. Internal wavy (solid) lines correspond to the Pomeron (the $f$-Reggeon).}
\label{fregg}
\end{figure}

For account of the $f$-Reggeon influence, we need to amplify (\ref{bare}) with the terms presented in Fig. \ref{fregg} (certainly, all the conributions should have a vertical 
cut through the middle).

Let us introduce the Fourier-image of this new function, 
\begin{equation}
\label{fourier}
\tilde T_{bare}(s\,,\,M_X\,,\,M_Y\,,\,\vec b_1\,,\,\vec b_2)\equiv\frac{1}{(16\pi^2s)^2}
\int d^2\vec\Delta_1 d^2\vec\Delta_2\;e^{i\vec\Delta_1\vec b_1}\;T_{bare}(s\,,\,M_X\,,\,M_Y\,,\,\vec\Delta_1\,,\,\vec\Delta_2)\;e^{-i\vec\Delta_2\vec b_2}\,.
\end{equation}
Then the DDD cross section (with absorptive corrections taken into account) can be represented as \cite{eden}
\begin{equation}
\label{diff}
16\pi^3s^2\frac{d^3\sigma_{\rm DDD}}{dt\,dM_X^2\,dM_Y^2} = (4s)^2\hskip -0.1cm\int \hskip -0.05cm d^2\vec b_1d^2\vec b_2\,e^{-i\vec\Delta\vec b_1}e^{i\vec\Delta\vec b_2}
\left[e^{i\delta(s,b_1)}\,\tilde T_{bare}(s\,,\,M_X\,,\,M_Y\,,\,\vec b_1\,,\,\vec b_2)\,e^{-i\delta^*(s,b_2)}\right]\,, 
\end{equation}
where $\delta(s,b)$ is the EDS eikonal in the impact-parameter representation \cite{godizov}:
$$
\delta(s,b) = \frac{1}{16\pi^2 s}\int d^2\vec\Delta\;e^{i\vec\Delta\vec b}\;\Omega_{\rm EDS}(s,-\vec\Delta^2) = \frac{1}{16\pi s}\int_0^{\infty}d(\vec\Delta^2)\,
J_0(b\,|\vec\Delta|)\,\Omega_{\rm EDS}(s,-\vec\Delta^2)= 
$$
\begin{equation}
\label{eik}
= \frac{1}{16\pi s}\int_0^{\infty}d(-t)\,J_0(b\sqrt{-t})\left\{\left(i+\tan\frac{\pi(\alpha_{\rm P}(t)-1)}{2}\right)
g^{(p)^2}_{\rm P}(t)\;\pi\alpha'_{\rm P}(t)\left(\frac{s}{2s_0}\right)^{\alpha_{\rm P}(t)}+\right.
\end{equation}
\vskip -0.1cm
$$
\left.+\,\left(i+\tan\frac{\pi(\alpha_f(t)-1)}{2}\right)g^{(p)^2}_f(t)\;\pi\alpha'_f(t)\left(\frac{s}{2s_0}\right)^{\alpha_f(t)}\right\}\,.
$$
\vskip -0.1cm
\begin{table}[ht]
\begin{center}
\begin{tabular}{|l|l|}
\hline
\bf Parameter          & \bf Value         \\
\hline
$\alpha_{\rm P}(0)-1$  &  0.114            \\
$\tau_{\rm P}$         &  0.552 GeV$^2$    \\
$g^{(p)}_{\rm P}(0)$   & 13.1   GeV        \\
$a_1$                  &  0.276 GeV$^{-2}$ \\
$\alpha_f(0)$          &  0.61             \\
$\tau_f$               &  1.54  GeV$^2$    \\
$g^{(p)}_f(0)$         & 18.2   GeV        \\
$a_2$                  &  0.47  GeV$^{-2}$ \\
$g_{\rm PPP}(0,0,0)$   &  0.5   GeV        \\
$g_{{\rm PP}f}(0,0,0)$ &  0.2   GeV        \\
$g_{{\rm P}ff}(0,0,0)$ &  1.3   GeV        \\
\hline
\end{tabular}
\end{center}
\vskip -0.2cm
\caption{The parameter values for (\ref{pomeron}) obtained via fitting to the EDS and SDD experimental data (the fitting details can be found in \cite{godizov,godizov1}).}
\label{tab1}
\end{table}
\vskip 0.2cm
Any Regge trajectory and the corresponding Reggeon couplings to various hadrons should be universal in different hadron-hadron reactions. Therefore, for description of the 
nucleon-nucleon DDD observables, the test parametrizations for the Pomeron and $f$-Reggeon Regge trajectories and for their couplings to nucleon should be the same as in the 
EDS and the SDD \cite{godizov,godizov1} (it also concerns the triple-Reggeon vertices): 
$$
\alpha_{\rm P}(t) = 1+\frac{\alpha_{\rm P}(0)-1}{1-\frac{t}{\tau_{\rm P}}}\;,\;\;\;\;\alpha_f(t) = \frac{\alpha_f(0)}{1-\frac{t}{\tau_f}}\;,
$$
\vskip -0.2cm
\begin{equation}
\label{pomeron}
g^{(p)}_{\rm P}(t)=\frac{g^{(p)}_{\rm P}(0)}{(1-a_1\,t)^2}\;,\;\;\;\;g^{(p)}_f(t)=\frac{g^{(p)}_f(0)}{(1-a_2\,t)^{3/2}}\;,
\end{equation}
\vskip -0.2cm
$$
g_{\rm PPP}(t_1,t_2,t_3)\approx g_{\rm PPP}(0,0,0)\,,\;\;\;g_{{\rm PP}f}(t_1,t_2,t_3)\approx g_{{\rm PP}f}(0,0,0)\,,\;\;\;g_{{\rm P}ff}(t_1,t_2,t_3)\approx g_{{\rm P}ff}(0,0,0)\,,
$$
\vskip 0.4cm
\noindent where the parameters take on the values presented in Table \ref{tab1}.

\begin{figure}[ht]
\vskip -0.2cm
\begin{center}
\includegraphics[height=8.15cm]{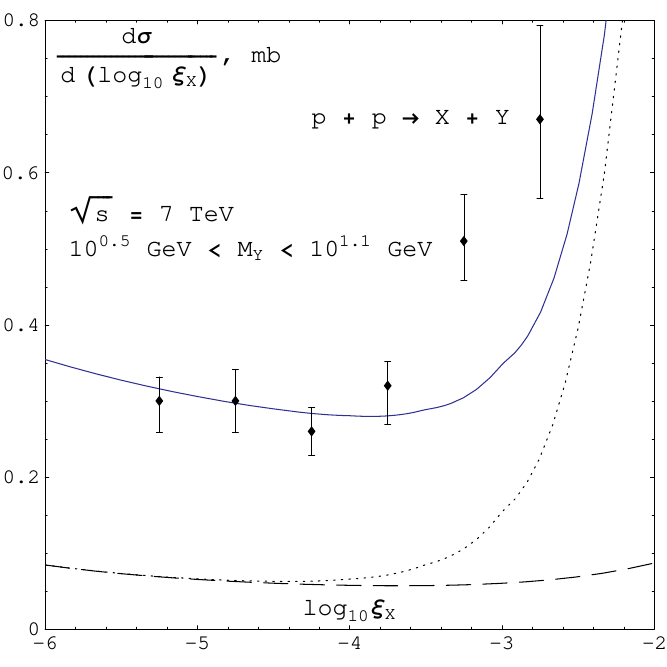}
\end{center}
\vskip -0.4cm
\caption{Description of the missing mass distribution ($\xi_X=M_X^2/s$) in the DDD of protons at $\sqrt{s}=7$ TeV. The data are taken from \cite{CMS}. The dotted (dashed) line 
corresponds to the two-Reggeon model with (without) the $f$-Reggeon loop term (see the first diagram in Fig. \ref{fregg}). The solid line corresponds to the bare amplitude 
amplification by the Odderon loop term (see Fig. \ref{odder}) for the case $\alpha_{\rm O}(t) = \alpha_{\rm P}(t)$ and $g_{\rm POO}(t_1,t_2,t_3)\approx g_{\rm POO}(0,0,0) = $ 0.16 GeV.}
\label{diffxi}
\end{figure}

Substituting values from Table \ref{tab1} to (\ref{pomeron}) and, then, to the expressions for the EDS eikonal and the DDD bare amplitude we can estimate the DDD 
differential cross section (\ref{diff}). Comparison of the two-Reggeon model predictions with the CMS data on the DDD $M_X$-distribution at $\sqrt{s}=7$ TeV \cite{CMS} is 
presented in Fig. \ref{diffxi} (the dotted and dashed lines). The huge divergence between the model curves and the data requires explanation.

\section*{3. The Odderon impact on the DDD observables}

\begin{figure}[ht]
\vskip-0.45cm
\begin{center}
\includegraphics[height=6cm]{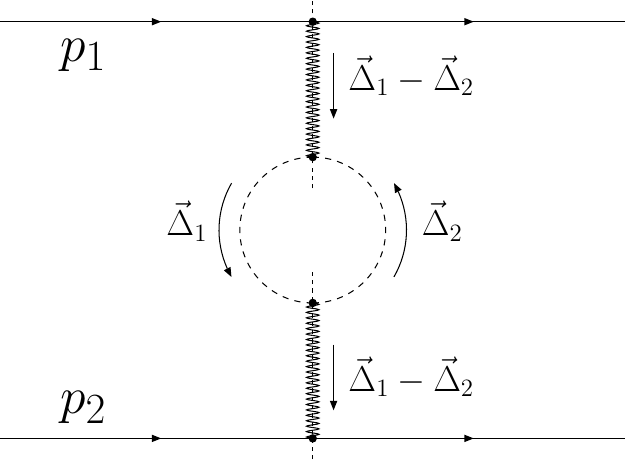}
\end{center}
\vskip-0.5cm
\caption{The Odderon loop contribution into the DDD amplified bare amplitude. The internal wavy lines are related to the effective Pomeron exchanges between the Odderon loop 
and the incoming protons.}
\label{odder}
\end{figure}
\vskip 0.3cm

The most possible reason of the two-Reggeon model \cite{godizov,godizov1} underestimation of the DDD cross sections is the missing of certain contribution(s) in the DDD bare 
amplitude. Namely, above we completely neglected the influence of the Odderon (the Pomeron $C$-odd counterpart). Let us consider the ``Odderon loop'' term (see Fig. \ref{odder}). To 
make the model as stiff as possible we set $\alpha_{\rm O}(t) = \alpha_{\rm P}(t)$ and $g_{\rm POO}(t_1,t_2,t_3)\approx g_{\rm POO}(0,0,0)$. Then such a contribution can be obtained 
from (\ref{bare}) just by the replacements $g_{\rm PPP}\to g_{\rm POO}$ and $\eta_+(\alpha)\to \eta_-(\alpha)$, where $\eta_+(\alpha)$ and $\eta_-(\alpha)$ are the signature factors 
for even and odd Reggeons 
\cite{collins}:
\begin{equation}
\label{sign}
\eta_+(\alpha) = i+\tan\frac{\pi(\alpha-1)}{2}\;,\;\;\;\;\eta_-(\alpha) = i-\cot\frac{\pi(\alpha-1)}{2}\;.
\end{equation}

\begin{figure}[ht]
\begin{center}
\includegraphics[height=8.15cm]{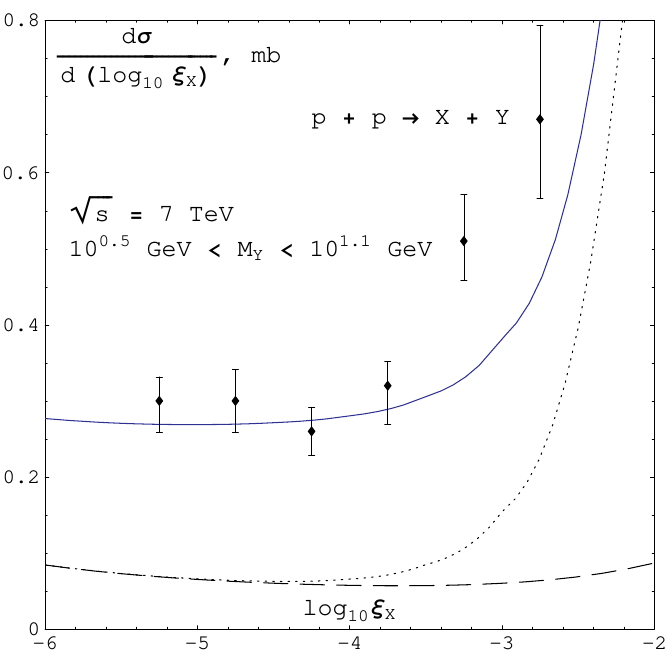}
\end{center}
\vskip -0.4cm
\caption{Description of the missing mass distribution ($\xi_X=M_X^2/s$) in the DDD of protons at $\sqrt{s}=7$ TeV. The data are taken from \cite{CMS}. The dotted and dashed lines 
are the same as in Fig. \ref{diffxi}. The solid line corresponds to the bare amplitude amplification by the Odderon loop term (see Fig. \ref{odder}) for $\alpha_{\rm O}(t)$ taken from 
(\ref{odd}) and $g_{\rm POO}(t_1,t_2,t_3)\approx g_{\rm POO}(0,0,0) = $ 0.16 GeV.}
\label{diffxi2}
\end{figure}

Fitting the value of $g_{\rm POO}(0,0,0)$ to the CMS data at $\sqrt{s}=$ 7 TeV and $M_X<150$ GeV \cite{CMS},\linebreak we obtain $g_{\rm POO}(0,0,0)=0.16$ GeV (see the solid line in 
Fig. \ref{diffxi}). Certainly, the condition $\alpha_{\rm O}(t) = \alpha_{\rm P}(t)$ is too strong, because the so-called exchange degeneration emerges in the case of those 
Reggeons which are composed of fermion and antifermion \cite{rossi}. As of the Pomeron and the Odderon, it is quite possible that $\alpha_{\rm O}(t) < \alpha_{\rm P}(t)$ at $t<0$. 
Keeping $g_{\rm POO}(0,0,0)=0.16$ GeV and setting $\alpha_{\rm O}(t)$ to be  
\begin{equation}
\label{odd}
\alpha_{\rm O}(t) = 1+\frac{\alpha_{\rm O}(0)-1}{1-\frac{t}{\tau_{\rm O}}}\;,\;\;\;\;\alpha_{\rm O}(0)-1=0.07\;,\;\;\;\;\tau_{\rm O}=0.4\,{\rm GeV}^2\;,
\end{equation}
we get the pattern presented in Fig. \ref{diffxi2}. The corresponding predictions for the DDD integrated cross sections are given in Table \ref{integr}. Now let us discuss the 
results of our modelling.

\section*{4. Discussion}

Certainly, introduction of the term presented in Fig. \ref{odder} is not sufficient for comprehensive description of the high-energy DDD of nucleons. We ignored the contributions 
with the\linebreak $f{\rm OO}$-vertices. As well, we neglected three terms with the $fff$-vertices and those contributions which contain the loops related to other secondary Reggeons 
($\omega$, $\rho$, $a$, $K^*$, {\it etc.}). The last ones are responsible for the observed significant growth of the DDD cross section with the decrease of the pseudorapidity gap 
(see Fig. \ref{diffxi2}). However, in the region of large rapidity gaps they are subdominant. 
\vskip -0.1cm
\begin{table}[ht]
\begin{center}
\begin{tabular}{|l|l|l|l|}
\hline
\bf Exp.     & \bf Kinematic range  &  $\sigma^{\rm exp}_{\rm DDD}(s)$, mb & $\sigma^{\rm model}_{\rm DDD}(s)$, mb \\
\hline
\cite{cdf}   & $\sqrt{s}=0.63$                 TeV,    $\;\;\ln[s\,s_0/(M_X^2M_Y^2)]>3$             &  3.42  $\pm$ 0.01 $\pm$ 1.09         &  4.2  (1.5)   \\ 
\cite{cdf}   & $\sqrt{s}=1.8$   \hskip 0.2 cm  TeV,    $\;\;\ln[s\,s_0/(M_X^2M_Y^2)]>3$             &  4.43  $\pm$ 0.02 $\pm$ 1.18         &  5.2  (2.2)   \\ 
\cite{ALICE} & $\sqrt{s}=0.9$   \hskip 0.2 cm  TeV,    $\;\;\ln[s\,s_0/(M_X^2M_Y^2)]>3$             &  5.6   $\pm$ 2.0                     &  4.0  (1.7)   \\ 
\cite{ALICE} & $\sqrt{s}=2.76$                 TeV,    $\;\;\ln[s\,s_0/(M_X^2M_Y^2)]>3$             &  7.8   $\pm$ 3.2 $\pm$ 0.2           &  6.1  (2.6)   \\ 
\cite{ALICE} & $\sqrt{s}=7.0$   \hskip 0.2 cm  TeV,    $\;\;\ln[s\,s_0/(M_X^2M_Y^2)]>3$             &  9.0   $\pm$ 2.6 $\pm$ 0.3           &  8.5  (3.6)   \\ 
\cite{totem} & $\sqrt{s}=7.0$   \hskip 0.2 cm  TeV,    $\;\;3.4$ GeV$<M_{X,Y}<$ 8 GeV               &  0.116 $\pm$ 0.025                   &  0.14 (0.05)  \\ 
\cite{CMS}   & $\sqrt{s}=7.0$   \hskip 0.2 cm  TeV,    $\;\;10^{-5.5}<M_X^2/s<10^{-2.5}$,           &  1.18  $\pm$ 0.02 $\pm$ 0.13         &  1.15 (0.50)  \\
                             &  \hskip 3.25 cm         $\sqrt{10}$ GeV$<M_Y<$ $10^{1.1}$ GeV        &                                      &               \\
\cite{CMS}   & $\sqrt{s}=7.0$   \hskip 0.2 cm  TeV,    $\;\;M_{X,Y}>10^{1.1}$ GeV,                  &  0.58  $\pm$ 0.01 $^{+0.13}_{-0.11}$ &  0.67 (0.25)  \\ 
                             &  \hskip 3.2 cm          $\ln[s\,m_p^2/(M_X^2M_Y^2)]>3$               &                                      &               \\
\hline
\end{tabular}
\caption{The model description of available data on the DDD integrated cross sections at ultrahigh energies. The data are taken from \cite{CMS,cdf,ALICE,totem}. The numbers in 
parentheses are the predictions of the two-Reggeon model (without the Odderon loop contribution).}
\label{integr}
\end{center}
\end{table}
\vskip -0.3cm

In its turn, the Odderon loop term absolutely dominates in the region of relatively large pseudorapidity gap (low missing masses). This phenomenon has a very simple explanation. 
Although the Pomeron coupling to the Odderon, $g_{\rm POO}(0,0,0)$, is noticeably smaller than the value of $g_{\rm PPP}(0,0,0)$ the PPP-interaction in the DDD of nucleons is 
outweighed by the POO-interaction due to the analytic structure of the Odderon signature factor (\ref{sign}). In the proposed model, the Odderon Regge trajectory $\alpha_{\rm O}(t)$ 
is supercritical: $1<\alpha_{\rm O}(t)< \alpha_{\rm P}(t)\le 1.114$ at $t\le 0$. Hence, 
\begin{equation}
\label{sign1}
|{\rm Re}\,\eta_-(\alpha_{\rm O}(t))| = \left|\cot\frac{\pi(\alpha_{\rm O}(t)-1)}{2}\right|\gg 1\;.
\end{equation}
This factor is the main reason of the Odderon dominance in the region of large pseudorapidity gaps. Despite of the fact that our consideration is model-dependent, the very structure 
of the odd Reggeon signature factor (\ref{sign}) is model-independent \cite{collins}. Therefore, the Odderon dominance at available energies will, as well, emerge in all those models 
where the Odderon is supercritical.

From the practical standpoint, the most important question is about the kinematic range wherein the contributions presented in Figs. \ref{pomer} and \ref{odder} are not contaminated 
by the secondary Reggeons' impact. At the LHC energies, 7 TeV $\le\sqrt{s}\le$ 14 TeV, that is the region of large missing masses, $M_{X,Y}>$ 10 GeV, and large pseudorapidity gaps, 
$M_X*M_Y<$ 1000 GeV$^2$. This kinematic range of the high-energy nucleon-nucleon DDD is the best for extraction of the Odderon Regge trajectory from the data on the DDD 
$t$-distribution. The objective Odderon dominance in the high-energy DDD of nucleons makes this hadron reaction much more suitable (than the EDS) for studying of the Odderon properties.

\section*{5. Conclusions}

In view of the aforesaid, we conclude:
\begin{itemize}
\item Contrary to the EDS and the SDD of nucleons, the Odderon impact on the DDD observables is crucial.
\item The DDD kinematic region \{7 TeV $\le\sqrt{s}\le$ 14 TeV, $M_{X,Y}>$ 10 GeV,\linebreak $M_X*M_Y<$ 1000 GeV$^2$, $\sqrt{-t}<1\div 2$ GeV\} is the best for extraction of the 
Odderon Regge trajectory from the data.
\end{itemize}

\end{document}